\documentclass[acmsmall,screen,nonacm]{acmart}

\newcommand{\Fn}[1]{\textsc{#1}}

\newcommand{\irkw}[1]{\mathsf{#1}}
\newcommand{\iralt}{\mid}

\newcommand{\sys}{\textsc{Shelob}}
\usepackage{amsmath}
\usepackage{booktabs,longtable,pdflscape}
\usepackage{graphicx}
\usepackage{booktabs}
\usepackage{xspace}
\usepackage{caption}
\usepackage{braket}
\usepackage{subcaption}
\usepackage{float} 
\usepackage{algorithm}
\usepackage[noend]{algpseudocode}
\usepackage{wrapfig}  
\algrenewcommand\algorithmicrequire{\textbf{Input:}}
\algrenewcommand\algorithmicensure{\textbf{Output:}}
\authorsaddresses{} 

\title{Shelob: Optimized Semantically Correct Lattice Surgery Compilation with ZX}

\author{Paige Raun}
\authornotemark[1]
\affiliation{
  \institution{University of Maryland}
  \city{College Park}
  \state{Maryland}
  \country{USA}
}
\author{Mattias Ehatamm}
\authornote{Both authors contributed equally to this work.}
\affiliation{
  \institution{University of Maryland}
  \city{College Park}
  \state{Maryland}
  \country{USA}
}

\author{Runzhou Tao}
\affiliation{
  \institution{University of Maryland}
  \city{College Park}
  \state{Maryland}
  \country{USA}
}

\begin{document}
\begin{abstract}
    
Quantum computing is entering a regime of fault-tolerant quantum computing (FTQC), characterized by performing reliable computation on inherently noisy quantum hardware by utilizing error-correction schemes such as the surface code. The leading protocol for computation on surface codes is lattice surgery, which involves "merges" and "splits" of surface code blocks resulting in stochastic corrections that later operations must account for. Most existing lattice surgery compilers do not account for merge corrections and schedule operations before the merges whose corrections they depend on, resulting in invalid surface code schedules. We present \sys, the first routing-level surface code compiler that schedules by Pauli flow, taking full advantage of lattice surgery while remaining valid under merge corrections. To achieve this, \sys{} lowers an input circuit to a semantically equivalent graph, identifies a dependency-respecting layered schedule, then routes lattice surgery operations using 3D routing techniques. \sys's schedules are validated for equivalence and correctability and compared against four state-of-the-art compilers. \sys{} performs $1.48\times$ to $2.72\times$ better than all other tools and validates each schedule against the input circuit and its Pauli flow, which together show it is correct on every measurement outcome.

\end{abstract}

\maketitle

\section{Introduction}

Quantum computing promises advances in physics \cite{Berry_2006,PRXQuantum.5.037001}, chemistry \cite{Yordanov_2020} and cryptography \cite{Shor_1997, Harrow_2009}, but today's physical qubits are too noisy to execute circuits of useful size. Fault-tolerant quantum computing (FTQC) overcomes this by encoding each logical qubit redundantly in a quantum error-correcting code and computing on the encoded qubits. For superconducting hardware, the leading code is the \textit{surface code}, which encodes one logical qubit in a 2D lattice of physical qubits called a \textit{patch} \cite{Fowler_2012}.

The leading protocol for computing on surface code patches is \textit{lattice surgery}, which realizes logical multi-qubit measurements by merging and splitting patches on a 2D grid. In our model, logical qubits sit at fixed positions on a chip, and distant qubits interact by ``routing'' a merge through the ancilla patches between them. Magic state injection, required for universal computation \cite{Bravyi_2005}, is performed by routing to patches at the edge of the chip. Lattice surgery is more expressive than a gate-by-gate reading of a circuit: for example, one qubit can control several CNOT gates within a single joint measurement. The \textit{compilation problem} is to find a lattice surgery schedule that implements a given circuit correctly and efficiently, where efficiency is measured by the \textit{spacetime volume} (STV) of the schedule: the area of the chip's bounding box multiplied by the number of timesteps.

Lattice surgery has a natural correspondence with the ZX-calculus \cite{de_Beaudrap_2020, Coecke_2011}, a graphical calculus in which a computation is a graph of ``spiders'' (nodes) connected by ``legs'' (edges). Splits and merges correspond to spiders, so a ZX-diagram can be read directly as a lattice surgery schedule, and rewrites that simplify the diagram also simplify the schedule.

\begin{figure}[t]
    \centering
    \includegraphics[width=.9\linewidth]{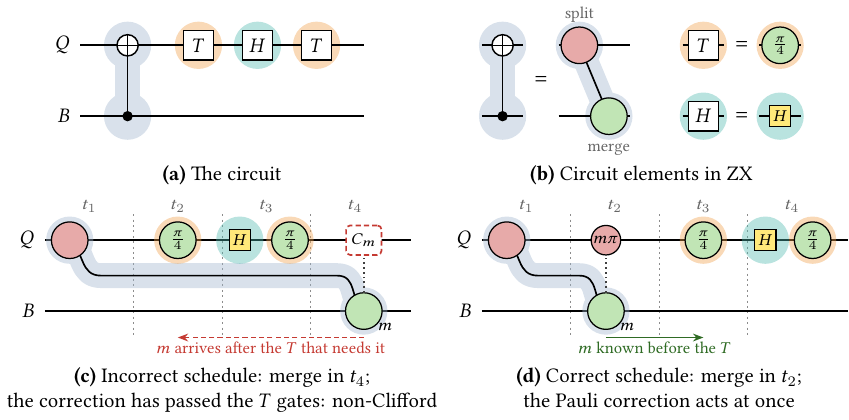}
    \caption{A merge scheduled after the $T$ gates that depend on it leaves a non-Clifford correction (c); scheduling it first leaves only a Pauli correction (d).}
    \label{fig:flow_violation_zx}
\end{figure}

This correspondence is less direct than it appears, because merges are nondeterministic. Every merge is a measurement with a uniformly random outcome, and a $-1$ outcome leaves a Pauli byproduct on one of the patches involved. While this byproduct meets only Clifford operations, it can be tracked classically at no cost. When it reaches a non-Clifford operation such as a $T$ gate, it changes the correction that operation requires, so the merge outcome must be known \textit{before} that correction is applied. Figure~\ref{fig:flow_violation_zx} shows a schedule that violates such a dependency: the merge completes after the $T$ gates that depend on it, and its byproduct can no longer be corrected by a Pauli.

Existing compilers \cite{zhou2026topolslatticesurgerycompilation, kim2026spiderlsleveragingzxreduction, 10.1145/3720416, Hamada_2026, Litinski_2019} handle these dependencies in one of two unsatisfying ways. Some \cite{10.1145/3720416} keep the gate-by-gate order of the circuit, which respects every dependency but forgoes the joint measurements in which the parallelism of lattice surgery lies. Others \cite{zhou2026topolslatticesurgerycompilation, kim2026spiderlsleveragingzxreduction, Hamada_2026} exploit that parallelism but schedule non-Clifford operations without regard to the merges they depend on. Their schedules are guaranteed correct only if every such merge returns $+1$, an event whose probability decays exponentially in the number of violated dependencies.

Our key insight is that this ordering problem has already been solved in another setting. \textit{Pauli flow} \cite{Browne_2007} was introduced to make measurement-based quantum computing (MBQC) \cite{PhysRevLett.86.5188} deterministic: it gives a partial order on measurements under which every outcome can be corrected, and every ZX-diagram obtained from a circuit has one. Pauli flow has been studied for the ZX-calculus \cite{Simmons_2021, Backens_2021}, and lattice surgery corrections have been noted in theoretical work \cite{de_Beaudrap_2020, Bombin_2024}, but no prior work uses Pauli flow to derive sufficient conditions for deterministic lattice surgery schedules, or compiles optimized schedules under them. We show that a schedule that implements the circuit when all merges return $+1$, and that respects the order given by Pauli flow, is correct on every measurement outcome.

Building on this result, we present \sys, a ZX-based lattice surgery compiler that respects Pauli flow by construction while minimizing STV. \sys{} translates the circuit into a ZX-diagram, extracts its Pauli flow, builds a layered IR in which every non-Clifford operation follows the merges it depends on, and routes the layers on the chip. Since Pauli flow removes scheduling freedom that existing compilers rely on, \sys{} recovers efficiency through three optimizations, each motivated by an observation about lattice surgery.

\textit{Sparse, flow-preserving reduction.} Reducing a ZX-diagram as far as possible does not yield a better schedule, because it creates large, dense spiders that congest the chip. \sys{} instead uses phase teleportation~\cite{Kissinger_2020}, which removes non-Clifford phases while keeping the diagram sparse, followed by rewrites that shape the diagram for routing without disturbing its Pauli flow. The result stays circuit-like yet keeps multi-leg spiders, each realized as a single joint measurement.

\textit{Layer merging.} Existing compilers keep every logical qubit at one fixed location, which limits how many operations a layer can hold. \sys{} merges a sparse layer into an adjacent one by temporarily creating a qubit on a free routing patch and moving it home afterwards, trading space for time.

\textit{3D routing.} On highly serial circuits, most routing space is idle in any given timestep. \sys{} exploits it with \textit{hub-and-trunk} routing and \textit{kinked legs}, which let an operation borrow free cells from an adjoining timestep and let consecutive layers overlap by one timestep (Sections~\ref{sec:routing} and~\ref{sec:ablation}).

Every schedule \sys{} emits is checked by translation validation against both the input circuit and the Pauli flow of its diagram. Compared with four state-of-the-art compilers, \sys's schedules have $1.48\times$ to $2.72\times$ lower STV on Clifford+$T$ circuits and $1.67\times$ to $5.36\times$ lower on arbitrary-angle circuits, even though three of the four baselines emit schedules that violate merge dependencies.

\paragraph{Contributions.}
The main contributions of this work are:
\begin{itemize}
    \item We identify merge corrections as a key barrier to the correctness of surface code compilation, and use Pauli flow to derive sufficient conditions for a lattice surgery schedule to be correct on every measurement outcome (Section~\ref{sec:semantic_model}).
    \item We design and implement \sys, a ZX-based lattice surgery compiler that enforces these conditions and exploits the resulting semantic model to produce schedules with low STV (Section~\ref{sec:method}).
    \item We validate every schedule \sys{} emits against the input circuit and the Pauli flow of its diagram, so each schedule passing both checks is correct on every measurement outcome (Section~\ref{validation}).
\end{itemize}

\section{Background and Related Works} 

For further information on error correction we refer you to \cite{Gottesman2026Surviving}, for lattice surgery to \cite{chatterjee2024latticesurgerydummies} and for the ZX-calculus to \cite{vandewetering2020zxcalculusworkingquantumcomputer}.

\subsection{Quantum Error Correction}

Realizing quantum computing at scale requires active correction of physical errors. This is usually accomplished using \emph{quantum error-correcting codes}, in which logical qubits are encoded in redundant physical qubits. \emph{Stabilizer codes} are codes defined in the joint $+1$ eigenspace of a set of tensor products of Pauli matrices known as \emph{stabilizers}, and are corrected through the parity measurement of these stabilizers. The two leading classes of error-correcting codes are topologically arranged codes like the surface code~\cite{Fowler_2012}, and long-range qLDPC codes like the bivariate bicycle family \cite{Bravyi2024}. This work is concerned with the former due to its implementability on hardware with connectivity constraints, such as superconducting qubits.

\subsubsection{Surface Code}

The surface code for code distance $d$ uses a lattice of $d \times d$ physical data qubits to encode a single logical qubit interwoven with weight-four X- and Z-type stabilizers (weight-two on the boundary). The larger the $d$, the more physical errors it takes to cause a logical error. Figure~\ref{fig:sc-patch} shows a logical qubit as a surface code patch. Each interior data qubit is flanked by two red and two green measurement qubits. Syndrome extraction is performed over $d$ rounds of stabilizer measurement, in which each of the check qubits is measured each round. The boundary of a surface code patch is considered \emph{smooth} or \emph{rough} depending on whether the X or Z checks are exposed. On a surface code patch, the logical $Z$ operator is a horizontal string of $Z$ operators from rough to rough boundary, and the logical $X$ operator is a vertical string of $X$ operators from smooth to smooth boundary.

Pauli frame tracking may be employed to implement Pauli gates without paying any time cost in the surface code. The surface code has a transversal Hadamard gate, though it leaves the planar surface in a different orientation, rotating a single patch so that the $X$ boundaries lie in place of the $Z$ boundaries, and vice versa.

A surface code \textit{chip} is built of many of these patches over a larger 2-dimensional lattice, as shown in Figure~\ref{fig:sc-patch}. It is important to note that a surface code patch need not have square dimensions, or even necessarily be rectangular.

\subsection{Lattice Surgery}

The leading fault-tolerant protocol for realizing computation in the surface code is \emph{lattice surgery}, a technique that performs logical operations through merging and splitting the boundaries of code patches. Lattice surgery follows from two basic primitives, the \emph{merge} and \emph{split}. For a detailed introduction to lattice surgery, see \cite{chatterjee2024latticesurgerydummies}.

\begin{figure}[b]
    \centering
    \includegraphics[width=\linewidth]{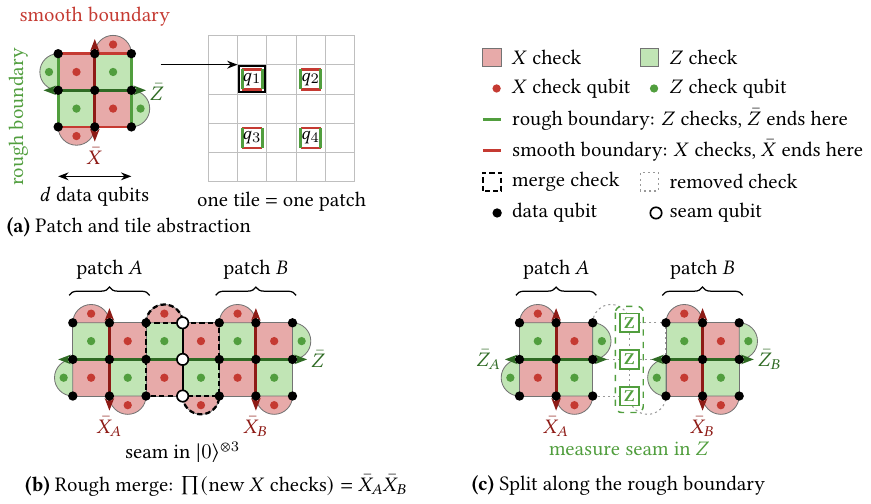}%
    \begin{subfigure}{0pt}\phantomsubcaption\label{fig:sc-patch}\end{subfigure}%
    \begin{subfigure}{0pt}\phantomsubcaption\label{fig:sc-merge}\end{subfigure}%
    \begin{subfigure}{0pt}\phantomsubcaption\label{fig:sc-split}\end{subfigure}%
    \caption{A surface code and corresponding merge and split operations}
    \label{fig:surface_code_combined}
\end{figure}

Figures~\ref{fig:sc-merge} and~\ref{fig:sc-split} show lattice surgery merge and split operations across rough boundaries on a pair of surface code patches; analogous smooth operations may be considered. A rough \emph{split} is performed by measuring physical $Z$ operators vertically within a surface code patch. This creates two "child" patches, which share the original patch's logical $X$ operator, while their logical $Z$ operators multiply to obtain the original patch's $Z$ operator. When the physical $Z$ operators measure to $-1$, corrections are applied using vertical chains of physical $X$ operators on both sides. This may be viewed as a fan-out in the $X$ basis, copying the $X$ operator and spreading the $Z$ operator.

A rough \emph{merge} is performed on two parent patches by initializing physical qubits in state $\ket{0}$ along their rough boundaries, and measuring the corresponding $X$ and $Z$ stabilizers added in this operation. This results in a single child patch. This realizes an $X_1 \otimes X_2$ measurement between the two patches, eliminating the original $Z_1$ and $Z_2$ operators, which anticommute with the measurement. The child's $Z$ logical operator is the product of the original two $Z$ logical operators. The outcome of the $X_1\otimes X_2$ measurement determines whether the $X$ logicals of each parent are the same or different. If $+1$, they become the same logical operator. If not, there is a \emph{choice} of which of the parent patches to adapt the child's logical $X$ operator to. For whichever is chosen, a string of $Z$ operators runs from the seam to the other patch's boundary. This is equivalent to applying a $Z$ on the adapted parent \emph{before} the merge. If both parents are unentangled with other qubits, correcting this $Z$ is not possible in general.  

Both the merge and split operations have \emph{smooth} analogues in which $Z/X$ are interchanged in the definitions. It is important to understand that the outcome of a lattice surgery merge is \emph{nondeterministic} and negative outcomes are nontrivial to uncompute in general. However, lattice surgery may be used to deterministically implement quantum circuits. For example, a CNOT may be implemented through a rough split of the target qubit, followed by a smooth merge with the control. This is because the $X$ correction from the smooth merge may be moved to the other branch of the rough split, and adapted into the Pauli frame. A T injection is implemented by first obtaining a surface code patch in the state $\ket{T}$, through distillation or cultivation, and performing a $Z \otimes Z$ merge between the magic state and the data qubit, followed by a conditional $S$ correction. 

\begin{wrapfigure}{r}{.45\textwidth}
    \centering
    \includegraphics[width=\linewidth]{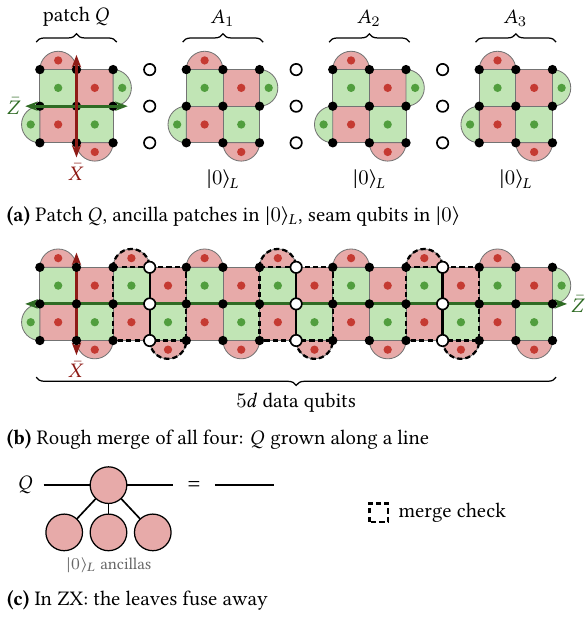}
    \caption{Patch growth through lattice surgery, with ZX correspondence}
    \label{fig:growth}
\end{wrapfigure}

The key to lattice surgery computation in the surface code is the use of \emph{ancilla patches} for \emph{routing}. These are surface code patches initialized in the $\ket{+}$ or $\ket{0}$ states and used for merges. Merging a data qubit with an ancilla patch results in a trivial correction and "grows" the data qubit's patch to include the ancilla. This may be done any number of times in a single timestep, resulting in a patch that is "routed" to a desired point. Thus, a CNOT between two patches with many ancilla patches between them may be realized in two timesteps just as though they were adjacent. Using a 2D grid of surface code patches, and viewing time as a third dimension, lattice surgery schedules can be drawn as 3D voxel structures; topologically equivalent structures implement the same logical map.

\subsection{ZX-calculus}
In this section, we introduce the ZX-calculus, which underlies our intermediate representations and has a convenient correspondence with lattice surgery. For a detailed introduction, refer to \cite{vandewetering2020zxcalculusworkingquantumcomputer}.

\begin{figure}[b]
    \centering
    \begin{subfigure}[b]{0.43\textwidth}
        \centering
        \includegraphics[width=\linewidth]{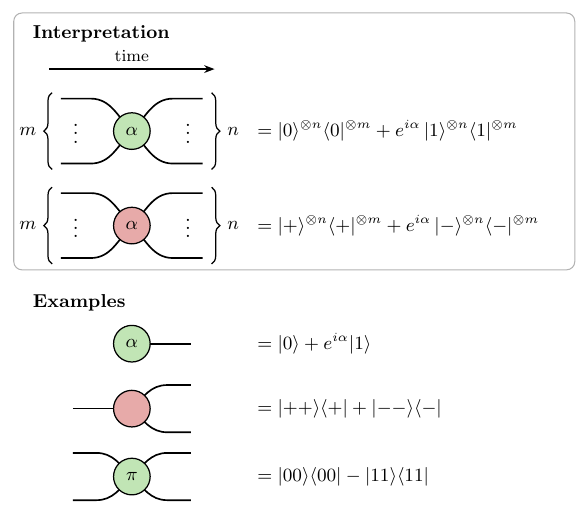}
        \caption{Interpretation of ZX spiders as tensors}
        \label{fig:zx_spider_tensors}
    \end{subfigure}
    \hfill
    \begin{subfigure}[b]{0.52\textwidth}
        \centering
        \includegraphics[width=\linewidth]{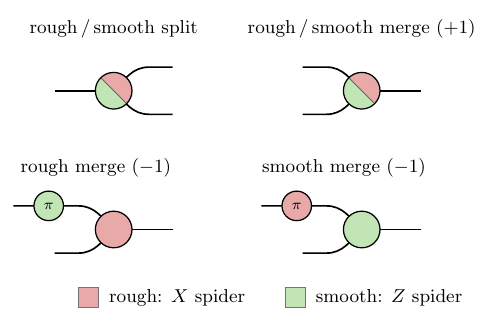}
        \caption{Correspondence of lattice surgery operations and ZX-calculus}
        \label{fig:lattice_surgery_zx}
    \end{subfigure}
    \caption{ZX-calculus interpretations}
    \label{fig:background}
\end{figure}

The ZX-calculus is a graphical language composed of ZX-diagrams and rewrite rules on those diagrams. A ZX-diagram is an undirected multi-graph built of red (X-type) and green (Z-type) nodes called \emph{spiders} with edges called \emph{legs}, and yellow \emph{Hadamard boxes}. A ZX spider can have a \emph{phase} in $[0, 2\pi)$, which is labeled above the spider. ZX-diagrams are tensor networks, and may be read in a time direction. This paper views time as progressing from left to right, and the tensor correspondences are pictured in Figure~\ref{fig:zx_spider_tensors}.

\newpage
\begin{wrapfigure}{r}{.4\textwidth}
    \centering
  \includegraphics[width=0.4\textwidth]{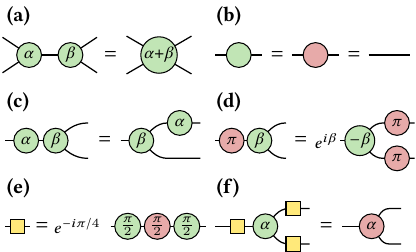}%
  \begin{subfigure}{0pt}\phantomsubcaption\label{fig:fusion}\end{subfigure}%
  \begin{subfigure}{0pt}\phantomsubcaption\label{fig:identity_removal}\end{subfigure}%
  \begin{subfigure}{0pt}\phantomsubcaption\label{fig:same_color_commutation}\end{subfigure}%
  \begin{subfigure}{0pt}\phantomsubcaption\label{fig:pi_commutation}\end{subfigure}%
  \caption{Basic ZX identities.}
  \label{fig:zx-rules}
\end{wrapfigure}

The ZX-calculus may be manipulated by a number of known \emph{rewrite rules}. Among these are \emph{spider fusion} (Figure~\ref{fig:fusion}), which allows fusion of connected spiders of the same color by summing their phases, and the \emph{$\pi$-commutation} (Figure~\ref{fig:pi_commutation}) rule, which allows a spider with phase $\pi$ to "pass through" a differently colored spider by propagating itself to every other leg while negating that spider's phase. Because of the tensor interpretation of phaseless spiders in Figure~\ref{fig:zx_spider_tensors}, phaseless degree-two spiders are seen to be equivalent to an empty wire. Similarly, phased degree-two spiders may "pass through" other spiders of the same color.

\paragraph{ZX-Lattice Surgery Correspondence}\label{sec:ZX_LS_cor} There exists a natural correspondence between ZX-calculus and surface code lattice surgery, elucidated by de Beaudrap and Horsman in \cite{de_Beaudrap_2020}. As seen in Figure~\ref{fig:lattice_surgery_zx}, a two-patch rough/smooth split corresponds to a red/green spider with one input and two output legs. Similarly, a two-patch rough/smooth merge with outcome $+1$ corresponds to a red/green spider with two input legs and one output leg. 

However, a merge with outcome $-1$ corresponds to a modified ZX-diagram, in which a spider with phase $\pi$ of the opposite color is placed on one of the legs. From the forward-time perspective of the ZX-calculus, this $\pi$-spider may not be easily undone, as it occurred on a wire that we no longer have direct access to. In order to implement the desired ZX-diagram, it is then necessary to commute the $\pi$-spider elsewhere in the diagram, on a wire we still have access to, so it may be added to the Pauli frame. The fact that merges are nondeterministic is explained by the fact that the ZX spider corresponding to a $+1$ outcome smooth merge implements $\ket{0}\bra{00}+\ket{1}\bra{11}$, a nonunitary operation. ZX-diagrams are universal over all linear maps between qubits, not just unitary ones, so there is no reason to expect to be able to deterministically implement an arbitrary ZX-diagram using quantum circuits.

\subsection{Flow Ordering}\label{background:flow}

We have shown that the direct correspondence of ZX-diagrams and lattice surgery actually represents a \emph{post-selected} version of lattice surgery, in which all merge outcomes are $+1$. To ensure that we may bring every branch back to the post-selected version using corrections, we make use of a graph-theoretic property known as \emph{Pauli flow}~\cite{Browne_2007, Simmons_2021}. If a ZX-diagram (equivalently a graph-like labeled open graph) has Pauli flow, there exists a set of corrections for any set of measurement outcomes to return to the post-selected branch. It also gives a partial order on the diagram's spiders that determines which spiders must wait for which merge outcomes. 

 A ZX-diagram is \emph{graph-like} if every spider is a $Z$-spider and every edge between spiders is a Hadamard edge; any ZX-diagram can be rewritten into an equivalent graph-like one~\cite{Duncan_2020} using basic transformations. A graph-like diagram is an MBQC graph state followed by a single-qubit measurement on each non-output vertex, and a $-1$ outcome at a vertex leaves a Pauli byproduct there. A \emph{Pauli flow}~\cite{Simmons_2021} assigns each measured vertex $u$ a correction set $g(u)$ and a strict partial order $\prec$: the graph-state stabilizer $X_{g(u)}Z_{\text{Odd}(g(u))}$, where $\text{Odd}(g(u))$ is the set of vertices with an odd number of neighbors in $g(u)$, cancels the byproduct at $u$, and every vertex it touches is either measured later than $u$, so the correction is absorbed into the Pauli frame, or already measured, so only its sign flips. A Pauli flow therefore guarantees deterministic execution on every measurement branch~\cite{Browne_2007}. Since byproducts never change the basis of a Pauli measurement, only non-Pauli vertices impose feed-forward dependencies: a non-Clifford vertex $u$ must wait for every $v$ with $u \in g(v)\cup\mathrm{Odd}(g(v))$. We use the \textit{focused} Pauli flow~\cite{Mitosek_2026}, a canonical form computable in time cubic in the number of spiders.

\subsection{Related Works} \label{sec:related_works}

Existing surface code compilers do not treat Pauli flow as a primitive and therefore several end up not tracking and not respecting it. We examined four existing tools: DASCOT~\cite{10.1145/3720416}, Efficient and High Performing Lattice-Surgery Compiler (EHP) \cite{Hamada_2026}, TopoLS \cite{zhou2026topolslatticesurgerycompilation} and SpiderLS \cite{kim2026spiderlsleveragingzxreduction}. Among the four, only DASCOT natively respects dependencies on every outcome. It does not simplify the circuit or use multi-qubit joint measurements, which is where the parallelism of lattice surgery lies, but for this reason does not violate any dependencies.

\begin{wrapfigure}{r}{.61\textwidth}
    \centering
    \includegraphics[width=\linewidth]{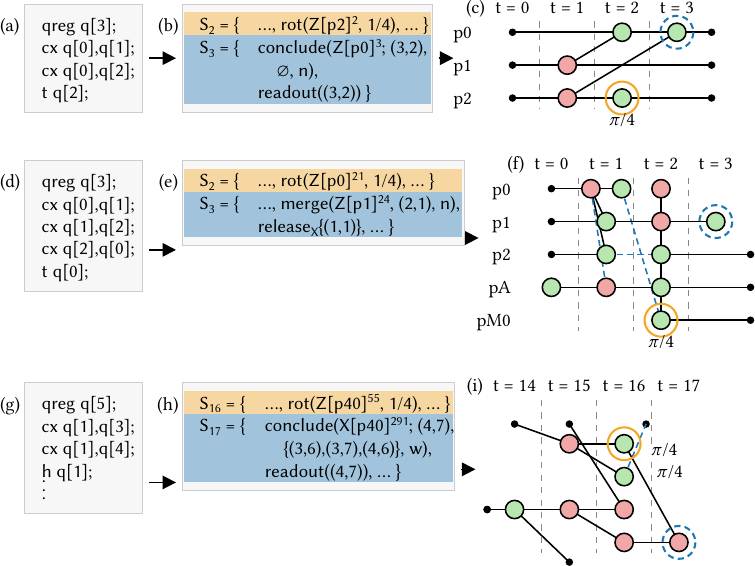}
    \caption{Isolation of dependency violations in existing tools}
    \label{fig:tool_breaks}
\end{wrapfigure}

Figure~\ref{fig:tool_breaks} studies the smallest identified dependency-breaking schedules from EHP (a--c), SpiderLS (d--f) and TopoLS (g--i). The operation scheduling algorithms used in these tools collapse STV but pull magic states earlier than their dependencies. For the center panels, each schedule was translated to our output IR (Section~\ref{sec:output_ir}), but in reality each tool has its own schedule output style. The TopoLS ZX-diagram and schedule are much larger than shown; we show only a section where a break is visible. In each figure, the injection occurs in the timestep before the outcome it depends on. Across our benchmarks EHP and SpiderLS produce much deeper dependency errors, the latter because a long-lived data patch is only measured out at its release; for TopoLS we observe no inversion deeper than two timesteps at its paper defaults.

In EHP \cite{Hamada_2026} the projection router lifts each routed path into time cell by cell, so the two ends of one multi-qubit operation land in different beats, and the per-patch instruction queue releases the next operation on a patch as soon as that patch's own end is placed. They produce efficient $+1$ schedules with a fast compile time; however, a $T$ on the first patch may be injected while the other end, whose outcome corrects it, is still pending. SpiderLS \cite{kim2026spiderlsleveragingzxreduction} utilizes both PyZX's full\_reduce and a DAG for layer packing. The reduction produces a graph with a valid Pauli flow, but that flow must be extracted and used to reorient the graph in order to preserve it when layering. Then the DAG greedily packs the layers, but that does not take into account the $T$ dependencies, only patch occupancy. TopoLS \cite{zhou2026topolslatticesurgerycompilation} applies hand-crafted ZX rewrite rules that do not reduce the graph past the circuit-like structure, so the original order is mostly preserved in their graph. Additionally, they do a form of greedy layering based on node depth, but they do not entirely pack their layers, cutting a block whenever a layer would hold more nodes than qubits. This saves their layers from pulling an operation too far forward. The break in TopoLS's logic as it pertains to Pauli flow is the placement each block's cubes and pipes take during the Monte Carlo tree search for geometric optimality, which rewards volume alone. This placement puts an injection one step before its dependencies in the observed cases. The rewrites and the layering are not inherently safe from Pauli flow breakage, but they are performed conservatively enough that they are not the main cause of Pauli flow breaks.

We identify these violations by translating each tool's native schedule into a ZX-diagram dated by timestep and checking it against the diagram's focused Pauli flow, with the same dependency rule we apply to \sys{}. The checker is included in our artifact. None of these tools claims to respect the Pauli flow, so none of these violations contradicts their respective results; we use these findings as a motivation to shape further developments in surface code compilation. 

\paragraph{Other Works} Litinski's Pauli-Based Computation \cite{Litinski_2019} compiles a circuit into a series of Pauli product rotations by commuting Clifford gates to the end of the circuit. This work provides a different execution model, and was not meant to be an optimized compiler. Edge-Disjoint Path Compilation(EDPC)~\cite{PRXQuantum.3.020342} performs circuit-based routing, and accepts only $CNOT$ and $T$ operations. EHP~\cite{Hamada_2026} compares directly against EDPC and outperforms it significantly. LaSsynth~\cite{Tan_2024} finds volume-optimal lattice surgery schedules for small subroutines, but is not a scalable compiler due to its use of a SAT solver for the problem.

\section{Correct Semantic Model of Lattice Surgery} \label{sec:semantic_model}

Every lattice surgery merge with a $-1$ outcome leaves a Pauli byproduct that later operations must account for. We track Pauli byproducts in the Pauli frame at no cost, and each non-Clifford injection is followed by its own conditional correction, either $S$ for $T$ gates or $R_z(2\theta)$ for $R_z(\theta)$ rotations with repeat-until-success. This conditional correction may be deferred, but only until the next non-Clifford it does not commute with. Past that point, the correction would nontrivially modify the non-Clifford, so it must be applied before then. This section shows how deterministic schedules are achieved, how we characterize their existence, and states \sys{}'s correctness guarantee.

\subsection{Deterministic Implementation} \label{semantic:determinism}

\begin{figure}[b]
    \centering
    \includegraphics[width=.7\linewidth]{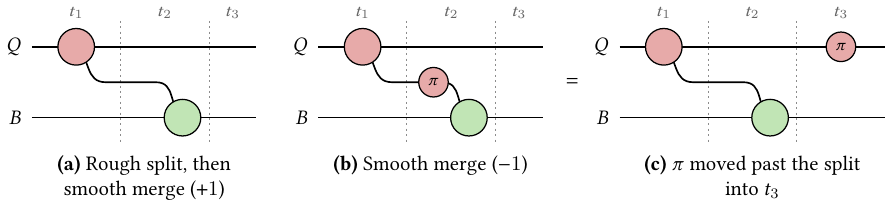}
    \caption{Deterministically implementing a CNOT using lattice surgery}
    \label{fig:cnot_lattice_surgery}
\end{figure}

Figure~\ref{fig:cnot_lattice_surgery} shows how a CNOT may be deterministically implemented. In the negative outcome of the merge, the $\pi$-correction is placed on the upper leg of the merge. Then, by using a rewrite rule, the $\pi$-spider is fused and unfused through the like-colored red spider on the target qubit and moved to a timestep after the merge takes place. Thus it may be absorbed into the Pauli frame. This is contrasted with the violation example in Figure~\ref{fig:flow_violation_zx}, where a $T$ gate is scheduled before the existence of the stochastic correction. The $\pi$ may still move forward, but flips the phase of the $T$ to $-\pi/4$, which the frame cannot absorb. Deterministically implementing a $T$ gate requires one more step. On a $-1$ merge outcome, the correction flips the phase of the injection, resulting in a $T^\dagger$. A conditional $S$ Clifford correction restores it up to a Pauli correction. Importantly, this $S$ correction may be performed at no time cost and need not touch the data patch by employing an \emph{autocorrected} $T$ injection~\cite{Litinski_2019}. The $S$ correction becomes the choice of measurement basis for an ancilla state touching the $T$ factory. It must, however, be measured before the next non-Clifford that the data qubit depends on. Figure ~\ref{fig:flow_violation_zx} violates exactly this, where $m$ arrives after the second $T$, by which point the pending correction has passed through the $H$ and $T$ and become non-Clifford.

\subsection{Utilizing Flow}\label{semantic:flow}

Pauli flow (Section~\ref{background:flow}) gives a sufficient order in which measurement outcomes must be known. In this work, we calculate the \emph{focused Pauli flow} as defined in \cite{Mitosek_2026}, which is a canonical and maximally general form of Pauli flow computed in time cubic in the spider count of the ZX-diagram. A $-1$ merge outcome is a byproduct at a vertex of $D$ (Lemma~\ref{lem:byproduct}), and the flow's correction set "pushes it forward". Through Clifford spiders it remains a Pauli and the frame absorbs it, so Clifford operations have no flow dependencies. It can flip the sign of non-Clifford rotations, so they must wait for every dependency $u$ given by the Pauli flow. \sys{} enforces this order as a scheduling constraint.

\subsection{Model}

We make precise when a schedule is correct, and when it is guaranteed by Pauli flow. Let $C$ be the input circuit, $D$ its corresponding graph-like ZX-diagram, and $(g, \prec)$ a Pauli flow of $D$ (Section~\ref{background:flow}). $\Sigma$ is a lattice surgery schedule that realizes $D$. The merges and splits of $\Sigma$ together form a diagram $D_\Sigma$, which is the map $\Sigma$ implements in the all-$(+1)$ branch. Routing merges add phaseless spiders and freshly prepared $\ket{0}/\ket{+}$ to $D_\Sigma$; fusing them reduces the diagram to $D$. A vertex $v$ is \textit{measured} after the completion of every merge that fuses into it.
\begin{definition}[Correction model]\label{def:corr}
$\Sigma$ may track Pauli corrections in the Pauli frame, and may apply, for each non-Clifford injection $u$ of angle $\theta$, one correction $R_z(2\theta)$ on $u$ ($R_z(\pi/2) = S$ for a $T$ rotation), at any point after $u$ completes but before the first non-Clifford it does not commute with, chosen from the outcomes measured by then. $\Sigma$ is
\emph{correct} if, on every branch of outcomes, $\Sigma$ with these corrections
implements $C$ up to global phase.
\end{definition}

A schedule may place an injection $u$ before an outcome it depends on only if the outcome arrives before $u$'s correction is due. It fails when the correction is due first (Proposition~\ref{prop:ooo}); respecting the
flow makes them correct on all of them (Theorem~\ref{thm:every}). Both rest
on the following correspondence.

\begin{lemma}[Merge byproducts are vertex byproducts]\label{lem:byproduct}
The $-1$ outcome of a merge of $\Sigma$ either acts trivially or adds $\pi$ to the phase of a single
spider $v$ of $D$: the Pauli byproduct of measuring $v$ with the opposite
outcome. Splits produce no byproduct.
\end{lemma}
\begin{proof}
By Figure~\ref{fig:lattice_surgery_zx}, a $-1$ merge places an opposite-colored $\pi$
on one leg of the merge spider. If that leg ends at a freshly prepared leaf in the $\pi$'s own basis, it is absorbed and acts trivially. Otherwise, it fuses into the adjacent spider of its
color, which fuses into a vertex $v$ of $D$. Recoloring along Hadamard edges maps a
$\pi$ phase to a $\pi$ phase, so the same holds in the graph-like form.
\end{proof}

\begin{proposition}[Out-of-order injection]\label{prop:ooo}
Let $u$ be a non-Clifford injection of angle $\theta$, $v$ a measurement whose $-1$ byproduct flips the sign of $u$, and $w$ the next non-Clifford that does not commute with $u$'s correction. If $w$ is injected before $v$ is measured, $\Sigma$ is not correct.
\end{proposition}
\begin{proof}
$u$'s correction must be applied before $w$, so it is chosen before $v$'s outcome exists, so it is the same
on the branches where $v$ returns $+1$ and $-1$. The corrections those
branches need differ by $R_z(2\theta)$, which is not a Pauli, so the frame
cannot make up the difference. Moving it past $w$ would change $w$ by a non-Clifford amount, which must be known when $w$ is applied. At most one of the two branches is
corrected.
\end{proof}

\begin{theorem}[Correctness on every branch]\label{thm:every}
Suppose $\Sigma$ implements $C$ on the all-$(+1)$ branch. If, for every
non-Clifford injection $u$ and every $v \neq u$ with
$u \in g(v) \cup \mathrm{Odd}(g(v))$, the outcome of $v$ is measured before
$u$'s correction is applied, then $\Sigma$ is correct.
\end{theorem}
\begin{proof}
Fix a branch. By Lemma~\ref{lem:byproduct}, $u$'s own injection outcome negates $\theta$, and every other $-1$ outcome is a $\pi$ byproduct at vertices $v$ of $D$. For each such $v$ the stabilizer $X_{g(v)}Z_{\mathrm{Odd}(g(v))}$ cancels it, leaving Paulis on the other vertices of $g(v)\cup\mathrm{Odd}(g(v))$. Because $g$ is focused, each lands on an output, where the frame carries it, on a Pauli-measured vertex whose observable it commutes with, or on a non-Clifford $u$ with $u\in g(v)\cup\mathrm{Odd}(g(v))$, where it changes $\theta$ to $-\theta$ at worst. Since every such $v$ is measured before $u$'s correction is applied, that correction knows the total flip and applies $R_z(2\theta)$ when needed. Every branch therefore equals the all-$(+1)$ branch up to allowed corrections.
\end{proof}

Theorem~\ref{thm:every} is the condition \sys{} enforces when layering
(Section~\ref{sec:layering}), and the one its verifier checks
(Section~\ref{validation}). 

\section{Methodology}\label{sec:method}

\begin{figure}[h]
    \centering
    \includegraphics[width=.9\linewidth]{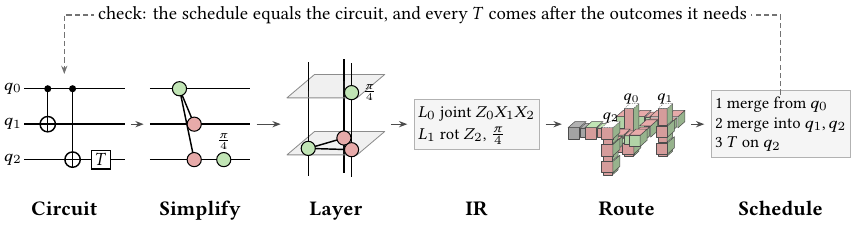}
    \caption{Overview of \sys's algorithm}
    \label{fig:overview}
    \Description{Pipeline of \sys{} from a QASM circuit to a lattice-surgery schedule.}
\end{figure}

The following section discusses each compilation step. Figure~\ref{fig:overview} outlines \sys{}'s process. Section~\ref{sec:IR} outlines IR definitions in order to motivate \sys's methodology and provide background. First, \sys{} pre-processes the quantum circuit through simplification and operation extraction. The operations are then layered and gated by Pauli flow. \sys{} translates the layered operations into \sys{}'s IR, which contains which ZX nodes each operation pertains to, what layer they must be in, whether a path has a Hadamard, which basis each operation is in and any phases. \sys{} then routes each operation from the IR layer by layer using optimizations like star splitting and layer merging when appropriate. As each timestep is routed, the physical realization of its instructions is appended to the schedule. Validation of these steps is discussed in Section~\ref{validation}.

\subsection{IR}\label{sec:IR}

\sys{} utilizes three main intermediate representations: ZX-diagram, layered IR and output schedule. Novel IRs are described below. \sys{}'s ZX representation is a standard ZX-diagram formulation and is not discussed in this section. 

\subsubsection{Layered IR} \label{sec:layered_ir}

The layered IR is the handoff between the operation extraction and the router. It expresses an idealized schedule layer by layer. It describes the computation as a program over \emph{lines}, where each line is the timeline of one surface-code patch ($q_0, q_1, \dots$). The program is a sequence of \emph{layers}; each layer is a set of operations that can execute concurrently, and every line takes part in at most one operation per layer. A layer is therefore an idealized timestep: it ignores chip geometry and assumes every operation completes in one step, so the router may stretch one layer over several timesteps.

\subsubsection{Output Schedule IR} \label{sec:output_ir}

Our output schedule reads similarly to the layered IR but with operations in the timesteps in which they are actually realized, as well as the lowering to the chip geometry. It shares the layered IR's legs and rotations: every leg still names its Pauli basis and the ZX vertex it realizes, but now refers to a patch on the chip rather than to a line. The schedule differs from the IR in two ways. First, it is indexed by \emph{timesteps}, the steps in which instructions are actually executed, rather than by layers, and a single IR operation may span several timesteps. Second, joint measurements no longer appear as single operations: each is lowered to lattice-surgery instructions that name the grid cells and faces they act on. 

\begin{figure*}[t]
\centering
\small
\[
\begin{array}{@{}r@{\;\;}c@{\;\;}l@{\qquad}l@{}}
\multicolumn{4}{@{}l}{\textbf{Common}}\\[2pt]
P &::=& X \iralt Z & \text{Pauli basis}\\
\lambda &::=& P[x]^{v} \iralt P[x]^{v\,\irkw{H}}
  & \text{leg: } x \text{ contributes } P \text{ for ZX vertex } v\text{; } \irkw{H}\text{: Hadamard on the leg}\\
\rho &::=& \irkw{rot}(\lambda, \theta) & \text{rotation by } \theta\pi\text{, } \theta \in \mathbb{Q}\\[6pt]
\multicolumn{4}{@{}l}{\textbf{Layered IR} \quad (x ::= q_i\text{, a line: one patch's timeline})}\\[2pt]
o &::=& \irkw{joint}(\lambda_0;\, \lambda_1, \dots, \lambda_k) \iralt \irkw{idle}(q_i) \iralt \rho
  & \lambda_0 \text{ is the hub, } k \ge 1\text{; idle holds a patch for one layer}\\
\beta &::=& \irkw{in}(q_i, v) \iralt \irkw{out}(q_i, v) & \text{circuit input / output landing on a line}\\
d &::=& q_i \,@\, \tau \;\; \beta^{*} & \text{line on chip track } \tau\\
L &::=& \{\, o_1, \dots, o_m \,\} & \text{layer: the } o_j \text{ touch disjoint lines}\\
\Pi &::=& d^{*} \,;\; L_0 \,;\, \cdots \,;\, L_n & \text{program}\\[6pt]
\multicolumn{4}{@{}l}{\textbf{Lattice-surgery schedule} \quad (x ::= p_j\text{, a patch})}\\[2pt]
c &\in& [h] \times [w] & \text{cell (row, column); } C \text{ a set of cells; } f \in \{\irkw{n},\irkw{s},\irkw{e},\irkw{w}\}\\
\iota &::=& \irkw{prep}_P(C) \iralt \irkw{release}_P(C) & \text{prepare / measure out ancilla cells}\\
  &\iralt& \irkw{merge}(\lambda, c, f) & \text{merge } \lambda \text{ through port cell } c \text{ on face } f\\
  &\iralt& \irkw{keep}(\lambda, c) & \text{cell } c \text{ survives the release, held for } \lambda\\
  &\iralt& \irkw{conclude}(\lambda_1, \dots, \lambda_k;\, c, C, f) & \text{the legs' concluding merge from kept cell } c \text{ via corridor } C\text{, leaving by } f\\
  &\iralt& \irkw{readout}_P(c) & \text{measure out the kept cell}\\
  &\iralt& \rho\\
S &::=& \{\, \iota_1, \dots, \iota_m \,\} & \text{timestep}\\
\Sigma &::=& h \times w \,;\; (p_j \,@\, c)^{*} \,;\; S_1 \,;\, \cdots \,;\, S_T
  & \text{chip size, initial placement, timesteps}
\end{array}
\]
\caption{The layered IR and the lattice-surgery schedule language for our compiler}
\label{fig:ir-languages}
\Description{Grammar of the layered IR and the lattice-surgery schedule:
a common part (legs and rotations), then the constructs unique to each.}
\end{figure*}

\begin{figure}[t]
\centering
\small
\[
\begin{array}{@{}l@{}}
\textbf{(a) Layered IR}\\[2pt]
\quad q_0 \,@\, 0 \;\; \irkw{in}(q_0, 4)\; \irkw{out}(q_0, 4) \\
\quad q_1 \,@\, 1 \;\; \irkw{in}(q_1, 3)\; \irkw{out}(q_1, 3) \\
\quad q_2 \,@\, 2 \;\; \irkw{in}(q_2, 5)\; \irkw{out}(q_2, 7) \\[2pt]
\quad L_0 = \{\, \irkw{joint}(Z[q_0]^{4};\, X[q_1]^{3},\, X[q_2]^{5}) \,\}
  \qquad \text{\emph{both CNOTs, one joint measurement}}\\
\quad L_1 = \{\, \irkw{rot}(Z[q_2]^{7},\, \tfrac{1}{4}) \,\}
  \qquad \text{\emph{the T}}\\[8pt]
\textbf{(b) Output schedule} \quad 5 \times 5;\;\; p_0 \,@\, (1,1),\; p_1 \,@\, (1,3),\; p_2 \,@\, (3,1)\\[2pt]
\quad S_1 = \{\, \irkw{prep}_X\{(0,0),(1,0)\},\; \irkw{merge}(Z[p_0]^{4}, (1,0), \irkw{e}),\;
  \irkw{keep}(X[p_1]^{3}, (0,0)),\; \irkw{keep}(X[p_2]^{5}, (0,0)),\; \irkw{release}_X\{(1,0)\} \,\} \\
\quad S_2 = \{\, \irkw{prep}_Z\{(0,1),(0,2),(0,3),(1,2),(2,2),(2,1)\}, \\
\qquad\quad \irkw{conclude}(X[p_1]^{3}, X[p_2]^{5};\, (0,0), \{(0,1),(0,2),(0,3),(1,2),(2,2),(2,1)\}, \irkw{e}), \\
\qquad\quad \irkw{release}_Z\{(0,1),(0,2),(0,3),(1,2),(2,2),(2,1)\},\; \irkw{readout}_Z(0,0) \,\} \\
\quad S_3 = \{\, \irkw{rot}(Z[p_2]^{7},\, \tfrac{1}{4}) \,\}
\end{array}
\]
\caption{The circuit of panel a in Figure~\ref{fig:tool_breaks} compiled by \sys{}. (a) The two CNOTs share their control, so the reduced ZX-diagram holds them as one joint measurement with hub $Z[q_0]$. (b) The lowering to the Output Schedule}
\label{fig:ir-example}
\Description{The layered IR and the output schedule of a three-qubit circuit with two
CNOTs and a T gate.}
\end{figure}

\subsection{Pre-processing}
\sys{} first pre-processes the ZX-diagram and performs operation extraction, prepping the graph for layering and routing. 

\paragraph{ZX Reduction} \label{sec:zx_reduction}

Any valid quantum circuit may be translated into a ZX-diagram, as all unitary operations between qubits can be represented through the blocks of the ZX-calculus \cite{Duncan_2020}.
\sys{} reads a QASM file with PyZX's \texttt{from\_qasm}~\cite{kissinger2020Pyzx} and reduces it by phase teleportation~\cite{Kissinger_2020}, which lets non-Clifford phases cancel or combine while preserving the circuit's structure, its Pauli flow and its unitary. \sys{} then applies \texttt{to\_graph\_like} to standardize the diagram and fuse Z--Z spiders.
Reduced ZX-diagrams can at times produce identity spiders, $\pi$ phases or wires with no operations. Since these can either be tracked through the Pauli frame or seen as a no-op, they are removed from the diagram.

\paragraph{Operation Extraction} \label{extraction}

\sys{} adopts the operation-extraction walk of SpiderLS~\cite{kim2026spiderlsleveragingzxreduction}. The walk assigns each spider of \sys{}'s processed ZX-diagram a surface-code patch and reads off two kinds of operation: CZ edges between spiders that both hold a live patch, and moves, which carry a patch along an edge to the next spider without a measurement. The chain of moves one patch makes is its \emph{patch life}, the analogue of a qubit's wire. After extraction the graph is rewired so all moves are linear and all remaining edges are cross-wire. This restores a circuit-like structure to the diagram. Each operation sits in one layer, chosen as described in Section~\ref{sec:layering}.

\subsection{Layering} \label{sec:layering}

Each operation from Section~\ref{extraction} is assigned a layer so that the diagram reads as a circuit. Each patch life is a wire, and every CZ edge joins two spiders in the same layer. Each CZ is placed in the earliest layer in which both of its spiders are live; a spider holds its patch until its last CZ, and then turns into the next spider on its wire through an H. Two guards bound this placement: a layer takes at most as many CZs as it has live spiders, and a non-Clifford spider is held until every measurement it depends on has completed (Theorem~\ref{thm:every}). These dependencies come from the focused Pauli flow of the processed diagram. The guard delays the spider's own measurement, not its CZs, to a strictly later layer than every outcome it depends on. When a patch life contradicts this order, \sys{} cuts the offending move into a CZ, so the two spiders hold separate patches and need only overlap. This order is \textit{stricter} than our correctness model, and allows us to route a layer simultaneously with the last routing timestep of a previous layer and stay within correctness. These layers form the operation schedule. \sys{} lets consecutive layers share one timestep, since a layer's last timestep is often sparse, with one or two operations concluding on a mostly empty chip. Layers that contain only identity spiders are deleted before routing.

\subsubsection{Layer Merging}
In many schedules across \sys{} and other tools on highly serial circuits like adders, individual layers contain very few operations, even when operations in adjacent layers are independent. For example, \sys{} frequently encountered a case in which layer $i$ contains $CZ(q_1, q_2)$, and $q_3$ is born from $q_1$ on layer $i+1$, which contains $CZ(q_3, q_4)$. The only thing preventing $CZ(q_3, q_4)$ from being executed on layer $i$ is that $q_3$ is not yet born. Instead, \sys{} can birth $q_3$ on layer $i$ through $CZ(q_1, q_3)$, allowing us to execute $CZ(q_3, q_4)$ on layer $i$ and then move $q_3$ back to $q_1$'s track once it is free so it may execute its next instructions early. Usually, there is not a home position for the early-birthed qubit, so \sys{} places it at a free routing cell on the chip. Merges are applied greedily from the last layer to the first, and a spider may take at most two CZs in a merged layer, one for each face of its patch. Layer merges are refused when they would violate flow dependencies, or need more than one early-birthed qubit.

\subsection{Routing}\label{sec:routing}
Once layering completes, \sys{} has a layered schedule in which each layer is a set of joint measurements that do not depend on one another. The next step is attempting to \textit{route} these layers in a number of timesteps as close as possible to the starting layer count.

\sys{}'s chip is the smallest sparse square architecture with a lattice point for every patch track of the layered schedule. Data qubits are placed at distance 2 from each other on lattice points; an extra ring of ancilla patches is placed around all lattice points for magic state factories and for accessibility of all edges of qubits. Patches are placed on the lattice points in row-major order of their tracks, and routing is confined to the bounding box of the placed patches extended by one cell on every side. This qubit mapping operation is largely arbitrary, and we find that due to the operation extraction routine, more sophisticated qubit mapping provides benefits that fade after the first few layers.
A seam of a patch is active if it is participating in a joint stabilizer measurement with its neighbor. This allows us to route past a qubit without interacting with it, and lets us define which measurements are taking place within a layer.

The routing algorithm takes in a layer of operations, selects batches of joint measurements to attempt to route in a single timestep, and proceeds to individually route each measurement. Joint measurements on only two qubits are implemented as \textit{kinked} legs when a kink path exists, while the rest are done with \sys{}'s \textit{hub and trunk} model. Because of the operation extraction procedure, all legs between spiders are either joint measurements in different bases or contain Hadamards, requiring them to occupy two timesteps. The high-level routing is described in pseudocode in Algorithm~\ref{alg:routing}. Within a timestep, concluding merges are routed first, then operations left partially routed by fission, and only then fresh operations of the front layer. The next layer begins in the timestep in which the previous layer's concluding merges land. Because surface code patches have two separate boundaries in each basis, a patch may participate in two commuting joint measurements in the same basis provided they route into different ports.

\begin{figure}
    \centering
    \begin{subfigure}[b]{0.43\textwidth}
        \includegraphics[width=\linewidth]{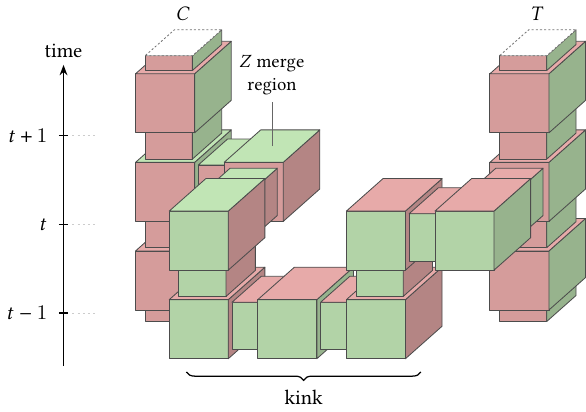}
    \caption{Kink through the past}
    \label{fig:kink}
    \end{subfigure}\hfill
    \begin{subfigure}[b]{0.52\textwidth}
        \includegraphics[width=\linewidth]{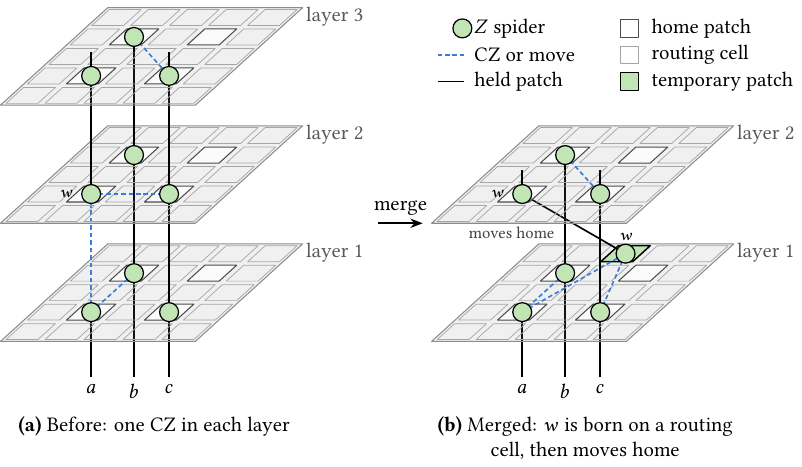}
    \caption{Layer merge example}
    \label{fig:layer_merge}
    \end{subfigure}
    \caption{Kinked-leg routing and layer merging}
    \label{fig:kink_layer_merge}
\end{figure}

\begin{algorithm}[t]
\caption{Lattice-Surgery Routing}
\label{alg:routing}
\begin{algorithmic}[1]
\Require layers $L_1,\dots,L_m$ of operations; grid $\Gamma$ with every patch placed
\Ensure schedule $\Sigma = (\Sigma_1, \Sigma_2, \ldots)$
\State $F := \emptyset;\ Q := L_1;\ \lambda := 1$ \Comment{pending concluding merges; open ops; front layer}
\For{$t := 1, 2, \ldots$ \textbf{until} $Q = F = \emptyset$ and $\lambda = m$}
  \State add $\Fn{ConcludingMerge}(k,\ell)$ to $\Sigma_t$ for each $(k,\ell) \in F$ with a free corridor; drop it from $F$, release $k$
  \If{no op or concluding merge of $L_\lambda$ remains in $Q \cup F$}
    \State $\lambda := \lambda + 1;\ Q := Q \cup L_\lambda$ \Comment{layer barrier}
  \EndIf
  \ForAll{$s \in Q$ whose patches are free at $t$}
    \If{$s$ has 2 legs and both halves of $\Fn{Split}(s)$ route at $t$, each with a one-step leg}
      \State commit both halves;\ $Q.\Fn{Remove}(s)$;\ \textbf{continue} \Comment{star splitting}
    \EndIf
    \State $(R, C, K) := \Fn{RouteKink}(s, t)$ \textbf{or else} $\Fn{GrowTrunk}(s)$
    \If{$C \neq \emptyset$}
      \State add $\Fn{JointMeas}(s, C, R)$ to $\Sigma_t$;\ $F := F \cup K$;\ replace $s$ in $Q$ by its unconnected legs, if any \Comment{fission}
    \EndIf
  \EndFor
  \State free every patch past its last use
\EndFor
\State \Return $\Sigma$
\end{algorithmic}
\end{algorithm}

\subsubsection{Kinked-leg Routing}
Kinked-leg routing allows two-timestep legs to be executed within a single timestep. Without it, two-timestep legs route to a kept cell at time $t$ and conclude the merge at time $t+1$ at the earliest in the other basis. This delays any operations which may directly depend on that measurement by a timestep until the concluding merge ends. A kinked leg changes its boundary orientation by routing through cells that were free in the previous timestep (Figure~\ref{fig:kink}). \sys{} finds these paths with an A*-based search from the hub's region, over the cells of timesteps $t$ and $t-1$ and boundary orientations. The search is bounded to a small neighbourhood of the two patches, so a kink is always a short path; when none is found the leg falls back to a two-timestep leg. A region is released as one piece and yields one parity bit, so it can carry at most one such leg. For this reason, only joint measurements with two patches are kinked. The soundness of these kinked legs is validated by tqec, \sys{}'s lattice surgery checker.

The A*-based search not only searches over the $3$D tile layout of the chip, but also over "cube orientations". It does not suffice to just route to a port in a desired basis, but also to ensure that the desired boundary type of the grown region borders that port. This notion is formalized in Section 3.4 of \cite{zhou2026topolslatticesurgerycompilation}, which gives rules for pipe movement in 3-D space. These constraints may be incorporated into the search while increasing its complexity by only a constant factor.

\subsubsection{Hub and Trunk Routing} For larger joint measurements, a "trunk" of ancilla cells grows out of a port of the hub in the merge basis. The hub port is chosen arbitrarily, and the trunk is a short simple path that aims to pass as close to target patches as possible. To reduce search space, its length is bounded by twice the number of legs plus two. Certain cells on the trunk are \textit{kept} past the timestep, chosen nearest their targets so that the concluding merge can route in the next timestep. When a kept cell is chosen, \sys{} plans the corridor of its concluding merge for the next timestep. If a corridor exists it is reserved; if not, the leg is deferred to a later timestep rather than stranding a kept cell with no route to its target. Plain cross-basis legs may share kept cells, while legs with Hadamards require their own. Legs the trunk cannot reach are split off and retried in another routing timestep as their own joint measurement with the hub. This may affect operation dependency within a layer, and is respected by the router.

\sys{}'s \textit{split-stars} optimization splits off kinked legs from joint measurements with 2 legs, allowing us to complete both parts of a joint measurement in a single timestep using kinked routing. The split is kept only when both halves complete in a single timestep.

An early-birthed patch from layer merging is placed on a free routing cell away from its parent and is merged back onto its home track as soon as that track is free.

\subsection{Operation Realization}
\sys{}'s routing implements a physical realization of gates as lattice surgery operations. They are outlined in this section. \sys{} transfers all Pauli gates, the spiders with $\pi$ phases, to the Pauli frame since these can be computed while decoding instead of requiring physical implementation \cite{Knill_2005}. Then Hadamards, S gates, and T-gates are handled as follows: 

\paragraph{Hadamard.} \sys{} never physically applies a Hadamard to a data patch. A Hadamard on a qubit's wire is tracked as a frame, the patch's physical boundaries are unchanged. Later measurements then merge through the opposite basis. A Hadamard on a leg is a transversal H on a routing cell, which exchanges the cell's boundaries, affecting routing.

\paragraph{Phase($\pi/2$).} $\pi/2$, or the S gate, is Clifford and needs no magic state. It is realized in place through Clifford state injection. A single free cell next to the target patch is claimed for a timestep and merged with the target. $3\pi/2$ or $S^\dagger$ is treated similarly. 

\paragraph{Phase($\pi/4$).} Phases of $\pi/4$ require a magic state. \sys{} therefore adopts the 'factory at the edge of the chip' convention that is common among routers \cite{zhou2026topolslatticesurgerycompilation, 10.1145/3720416, kim2026spiderlsleveragingzxreduction, Hamada_2026}. To realize the magic state, the receiving node routes to a boundary at the edge of the chip. A magic state in either basis is assumed available exactly at the edge. A corridor that cannot reach the edge in one timestep continues in the next. The conditional S correction of the injection is performed through an autocorrected $T$ injection as detailed in Section~\ref{semantic:determinism}, and thus does not occupy the qubit for a further timestep. In keeping with other works, we do not count magic state factories against spacetime volume~\cite{10.1145/3720416}.

\paragraph{Multi-patch Operations.} The details of multi-patch operations are outlined in Section~\ref{sec:routing}, but further justified  here. The two-step operation lets us generate $n$ disconnected ancilla patches with the needed stabilizers ready to merge with targets in a second timestep, as in Proposition~\ref{prop:two-step-prop}.

\begin{proposition}[Two-step $n$-leg spider]\label{prop:two-step-prop}
Merge hub $c$ with a region $R$ prepared in $\ket{+}$ (measure $Z_cZ_R$), split $R$
into cells $a_1,\dots,a_n$, then for each $i$ measure $X_{a_i}P_{t_i}$ and $Z_{a_i}$,
with $P_i \in \{X,Z\}$. This implements
\(
  \prod_{i=1}^{n} \mathrm{C}P_{c\to t_i}
\)
up to a Pauli byproduct. For an $X$ hub, exchange $X$ and $Z$.
\end{proposition}

\begin{proof}
The merge and split form one $Z$ spider copying $c$ onto $a_1,\dots,a_n$~\cite{de_Beaudrap_2020}.
Each leg is then the lattice-surgery CNOT of~\cite{Horsman_2012}, or the CZ when
$P_i = Z$, and these legs act on disjoint qubits.
\end{proof}

\subsection{Schedule Generation} As each timestep completes, the schedule records the realized routes and operations, building out timesteps instead of layers. The schedule opens with the chip's initial placement as timestep 0. Every recorded operation keeps the ZX vertex of each leg it realizes, so the schedule can be checked against the diagram without access to the compiler (Section~\ref{validation}). The full language is described in Section~\ref{sec:IR}.

\section{Translation Validation} \label{validation}

\sys{} checks its output by translation validation. \sys{} can validate every schedule it emits with the following four checks. (1) \emph{Rewrite preservation} uses PyZX to confirm that \sys's own edits to the reduced ZX-diagram leave it equal to the diagram PyZX's reduction produced. (2) \emph{Schedule equivalence} translates the emitted schedule back into a ZX-diagram and uses PyZX to confirm that it equals the un-simplified input circuit $C$ when every measurement returns $+1$. (3) \emph{Pauli flow preservation} computes the focused Pauli flow of \sys's edited diagram from check (1) with our flow solver and, using the ZX vertex each operation in the schedule records, confirms that every outcome a non-Clifford injection depends on is known before that injection's correction is applied. (4) \emph{Physical realization} translates the schedule into a block diagram for the external tool tqec~\cite{tqec}, which certifies that each operation is a valid lattice surgery construction and rebuilds a ZX-diagram from the geometry alone; we compare that diagram to $C$ as in check (2). Rewrite preservation runs during every compilation, and the other three checks run on the finished schedule. A schedule that passes schedule equivalence and Pauli flow preservation implements $C$ on every measurement branch (Theorem~\ref{thm:every}). These checks trust PyZX's parser and rewrites, our schedule-to-diagram translation, the vertex ids each operation records, our block adapter, tqec, and our flow solver, which the scheduler also uses.

\paragraph{Rewrite Preservation} 
\sys{} transforms the reduced diagram into a diagram, $D_1$, more compatible with our router. 
After all rewrites, and before empty wires are pruned, the edited diagram is compared to the diagram PyZX's reduction produced. Both are brought to normal form and matched with every input and output held at its register position. If they do not match, one is composed with the adjoint of the other and reduced to the identity. A success is a proof of equivalence. Since PyZX's normal form is not unique, a failure is not a disproof, so it does not stop compilation. The schedule is marked and routing continues. This check runs on every compilation by default and covers our own edits only. The PyZX reduction itself, and the pruning that follows, are covered by the schedule equivalence below, which compares against the un-simplified circuit.

\paragraph{Schedule Equivalence} \label{sec:schedule_equ}
Our schedule check takes the emitted schedule and translates it back into a ZX-diagram $D_2$. Each patch life is a wire, opened by its input or a preparation and closed by its output or a readout. Every operation that touches a patch adds a spider to its wire, colored by the basis it measures and carrying its angle. The $\pi$ phases the schedule tracks in its Pauli frame are placed back on their wires. A joint measurement joins the wires of its legs; a two-step leg's kept cell is a wire from the hub, which its concluding merge connects to the target through a parity spider of the opposite color. Every measurement is taken with outcome $+1$. The shape of $D_2$ comes from the schedule alone; the saved diagram supplies only the order of the register and the wires pruning removed. $D_2$ is compared to the original un-simplified input circuit $C$. This is done through a standard ZX equivalence check, where $C^\dagger$ is composed with $D_2$ and fully reduced \cite{kissinger2020Pyzx}. 
If the resulting diagram is the identity or a scalar of the identity then the two diagrams represent equivalent circuits. 

\[ C^\dagger \circ D_2 \;\rightsquigarrow\; \lambda\,\mathrm{id},\ \lambda \neq 0 \quad\Longrightarrow\quad D_2 = \lambda\,C. \]

Because $D_2$ comes from the records a controller would execute, a defect anywhere after parsing shows up as the same inequality. The comparison establishes equality on the all-$+1$ measurement branch; the remaining branches are the subject of the flow check that follows.

\paragraph{Pauli Flow Preservation}

The checker does not read the scheduler's dependencies. It computes the focused Pauli flow of $D_1$ itself and derives the binding dependencies. For every non-Clifford injection $u$ and every $v$ with $u \in g(v)\cup\mathrm{Odd}(g(v))$, the outcome of $v$ must be known before $u$'s correction is applied. Our emitted schedule is checked against these dependencies. The schedule records within it the model vertices an operation measures; these ids are unchanged from the diagram $D_1$ to the schedule. 
A vertex completes in the timestep its final leg finishes its operation. Each dependency is classified as satisfied, same-timestep or early. A same-timestep dependency is accepted because its bit can be folded into the injection's own correction, which is already conditional (Theorem~\ref{thm:every}). 

\paragraph{Physical Realization}
The schedule-equivalence check builds $D_2$ with \sys's own interpretation of what a merge, split or concluding merge denotes. A mistake in that interpretation would be shared by compiler and checker and could let an incorrect schedule pass. To close that gap, the same comparison is run a second time on a diagram that \sys{} does not produce. An adapter translates the schedule into the block model of tqec \cite{tqec}. 
Tqec validates that block graph against its own rules for surface-code constructions, refusing any contact that no lattice-surgery block realizes, and converts the valid graph to a ZX-diagram $D_3$ by its published cube-to-spider rule. $D_3$ is then compared to $C$ exactly as $D_2$ was. A schedule whose records claim the right operation but whose geometry does not realize it fails here, since tqec reads the geometry, not the records. What remains ours in this path is the translation into blocks and the comparison itself; the validity rules and the diagram are tqec's.

\paragraph{Correctness on Every Branch}

Together, these checks give a stronger guarantee than either alone: the schedule check shows $D_2 = \lambda C$ on the all-$+1$ branch, the first hypothesis of Theorem~\ref{thm:every}, and since the schedule measures the spiders of $D_1$ under unchanged ids, $g$ is a Pauli flow of the diagram the schedule implements, so a passing flow check is the second. Hence, for every schedule on which both checks pass, every branch implements $C$.

\section{Evaluation} \label{sec:eval}

We evaluate \sys{} against existing state-of-the-art surface code lattice surgery compilers using a benchmark set of practical non-Clifford circuits. The comparison tools have various degrees of dependency violations, yet \sys{} outperforms existing tools, regardless of the added focused Pauli flow ordering.

\subsection{Experimental Setup}\label{experimental_setup}

We compare our work with \textsc{TopoLS} \cite{zhou2026topolslatticesurgerycompilation}, DASCOT \cite{10.1145/3720416}, EHP \cite{Hamada_2026} and SpiderLS \cite{kim2026spiderlsleveragingzxreduction}. These tools take different approaches to produce lattice surgery schedules and therefore require disparate inputs. To provide a rigorous comparison, tools are compared on different gate sets and a variety of common quantum circuits.   

Following Litinski~\cite{Litinski_2019}, our primary metric is STV, which captures both how many resources a program needs and how long they must persist. We compute it as the area of the active bounding box on the chip times the number of timesteps (including the initial one), and measure every tool the same way on its code beats. The box spans every patch and every routed cell, with one exception: a cell DASCOT enters only to reach a magic-state patch from the side. We do not count these cells as they are only for picking up magic states and not additionally used for routing.

\paragraph{Arbitrary Angle Injection} In addition to evaluating our work on circuits synthesized to the Clifford+T gate set using Ross-Selinger synthesis, we run a separate set of benchmarks on circuits left in the Clifford+$R_z$ gate set. We do this because recent works \cite{zhou2026topolslatticesurgerycompilation, Sethi_2025, choi2023faulttolerantnoncliffordstate} have explored the possibility of arbitrary angle injection in the surface code, and though it is not considered the main model at the moment, we believe it will be increasingly discussed in the future. In this model, arbitrary angle states $\ket{\theta}$ may be injected, and upon merge failure, they require a correction of $Z$ rotation by $R_z(2\theta)$. This results in a repeat-until-success (RUS) protocol which we do not model here. Instead, we treat $\ket{\theta}$ states the same as $\ket{T}$ states, and point to these results as an indication of our method's efficacy in this regime. Existing tools do not use our arbitrary angle cost model assumption. Therefore, to best approximate our performance relative to others, we replace arbitrary rotations in place with standard T gates. 

Our benchmark suite contains 82 non-Clifford circuits generated by MQT Bench \cite{quetschlich2023mqtbench}, 6 Ising model circuits from ScaffCC/JKU ising\_model generator \cite{JavadiAbhari_2015, zulehner2019efficient} and 3 Heisenberg circuits from QED-C's Hamiltonian simulation benchmark \cite{Lubinski_2023}. We found MQT Bench to be lacking in coverage for Hamiltonian simulation tasks so we expanded the set with the two most commonly-referenced Hamiltonian Simulation applications, the Ising and Heisenberg models, for their applications to real-world problems and useful FTQC. A detailed list of our benchmarks can be found in Table~\ref{tab:MQT_benchmarks}. We translate our 91 benchmark circuits into three distinct benchmark suites: 
\begin{itemize}
    \item \emph{Original (with arbitrary angle injection)}: The circuits as generated: 82 from MQT Bench (target-independent level), 6 transverse-field Ising and 3 Heisenberg chains, 111,932 gates in total, 54\% non-Clifford (mostly arbitrary angle $R_z$). \sys{} reads these directly, as does SpiderLS; our harness relabels each non-$\pi/4$ phase that survives SpiderLS's full reduction as $\pi/4$, so each is costed as a single $T$ injection.
    
    \item \emph{Clifford (with arbitrary angle injection)}: 
    Same as original, but with gates incompatible with other tools ($CCNOT$, $CZ$, $SWAP$, $T^\dagger$) decomposed into $\{CNOT, H, S, T\}$. Arbitrary angle injections are replaced by placeholder $T$ injections and are treated identically by the tools that read them. DASCOT, EHP (CNOT and T only), and TopoLS (CNOT, H, S, T) read this version.
    
    \item \emph{Clifford+T (full decomposition)}: Each circuit rewritten into $\{H, X, Z, S, S^\dagger, T, T^\dagger, CNOT\}$ without optimization, with every arbitrary rotation approximated using Qiskit's Ross--Selinger synthesis tool \cite{javadiabhari2024quantumcomputingqiskit} at $\epsilon = 10^{-4}$; 5,161,644 gates in total, 38.2\% T. All five compilers, including \sys{}, read these identical files. We cut this benchmark at 30k $T$ gates as the decomposition dramatically increases the size of the circuits. 
\end{itemize}

All benchmarks were run on a computing cluster with nodes of two 64-core AMD EPYC 7763 chips (128 cores) and 512 GB of memory. Every tool runs for 1200s on a sparse square architecture or its equivalent; where a tool offers method choices, we report its best-performing one. DASCOT and SpiderLS run their default configurations. For EHP we use the artifact's magic-state router, compiling CNOT to its native CNOT instruction and each T to a ZZ measurement with a magic state. Of its eight routing methods, only the two that enforce the kink condition produce paths that implement the intended measurement; we report the better of these (Dijkstra projection with kink, topologically sorted). For TopoLS we enable the ZX and direction optimizations but use fewer MCTS iterations than the published defaults, which lets it complete more circuits within the budget. \sys's default run uses our optimizations mentioned in Section~\ref{sec:method}, including phase teleportation for T gate reduction. Phase teleportation is a tool of PyZX on a ZX-diagram but could be used to optimize other tools as well. In Section~\ref{sec:ablation} we compare \sys{} without this simplification and regardless report similar results. 

 \begin{table}[t]
 \centering
 \caption{Benchmarks used to evaluate \sys{} against similar tools. Generated from MQT bench, ScaffCC/JKU and QED-C }
 \label{tab:MQT_benchmarks}
 \footnotesize
 \setlength{\tabcolsep}{4pt}
 \resizebox{\ifdim\width>\linewidth\linewidth\else\width\fi}{!}{%
 \begin{tabular}{@{}l r l r r r r@{}}
   \toprule
   Family & $\#$ & Qubit counts & Gates & 2Q gates & Depth & Clifford+T gates \\
   \midrule
   \texttt{ae} & 6 & 8,\,10,\,12,\,16,\,20,\,32 & 206--2,767 & 59--1,007 & 102--486 & 19,208--332,478 \\
   \texttt{cdkm\_ripple\_carry\_adder} & 5 & 8,\,10,\,14,\,18,\,20 & 19--55 & 13--37 & 17--47 & 103--307 \\
   \texttt{draper\_qft\_adder} & 5 & 8,\,10,\,14,\,18,\,20 & 115--736 & 44--290 & 63--183 & 6,167--71,639 \\
   \texttt{grover} & 2 & 7,\,8 & 2,475--5,136 & 1,020--2,096 & 1,670--3,643 & 149,574--262,627 \\
   \texttt{half\_adder} & 5 & 7,\,9,\,13,\,17,\,19 & 17--371 & 10--163 & 11--205 & 87--21,873 \\
   \texttt{hhl} & 7 & 8,\,10,\,12,\,16,\,20,\,32,\,64 & 262--14,206 & 99--5,627 & 134--988 & 21,929--1,555,237 \\
   \texttt{hrs\_cumulative\_multiplier} & 4 & 9,\,13,\,17,\,21 & 426--2,655 & 128--800 & 393--2,481 & 39,230--245,075 \\
   \texttt{modular\_adder} & 5 & 8,\,10,\,14,\,18,\,20 & 113--253 & 46--145 & 73--245 & 113--6,179 \\
   \texttt{multiplier} & 4 & 8,\,12,\,16,\,20 & 159--2,547 & 65--824 & 133--2,246 & 9,995--225,489 \\
   \texttt{qft} & 7 & 8,\,10,\,12,\,16,\,20,\,32,\,64 & 148--5,414 & 56--2,140 & 55--503 & 13,950--667,726 \\
   \texttt{qftentangled} & 7 & 8,\,10,\,12,\,16,\,20,\,32,\,64 & 156--5,478 & 63--2,203 & 57--505 & 13,958--667,790 \\
   \texttt{qpeexact} & 7 & 8,\,10,\,12,\,16,\,20,\,32,\,64 & 147--5,630 & 56--2,226 & 75--747 & 11,657--682,981 \\
   \texttt{qpeinexact} & 7 & 8,\,10,\,12,\,16,\,20,\,32,\,64 & 149--5,630 & 56--2,226 & 75--747 & 12,946--683,679 \\
   \texttt{qwalk} & 2 & 8,\,10 & 4,436--8,744 & 1,758--3,414 & 3,110--6,420 & 208,704--332,613 \\
   \texttt{rg\_qft\_multiplier} & 4 & 8,\,12,\,16,\,20 & 273--3,225 & 120--1,572 & 183--2,295 & 16,338--240,074 \\
   \texttt{vbe\_ripple\_carry\_adder} & 5 & 7,\,10,\,13,\,16,\,19 & 12--44 & 6--22 & 10--34 & 96--352 \\
   \midrule
   \texttt{ising\_model} & 6 & 10,\,12,\,14,\,16,\,18,\,20 & 104--214 & 18--38 & 15 & 12,135--25,285 \\
   \midrule
   \texttt{heisenberg\_qedc} & 3 & 16,\,20,\,25 & 160--255 & 45--72 & 16 & 16,761--26,628 \\
   \bottomrule
   \end{tabular}}
\end{table}

\subsection{Results}

\begin{figure}[!htbp]
    \centering
    \includegraphics[width=\linewidth]{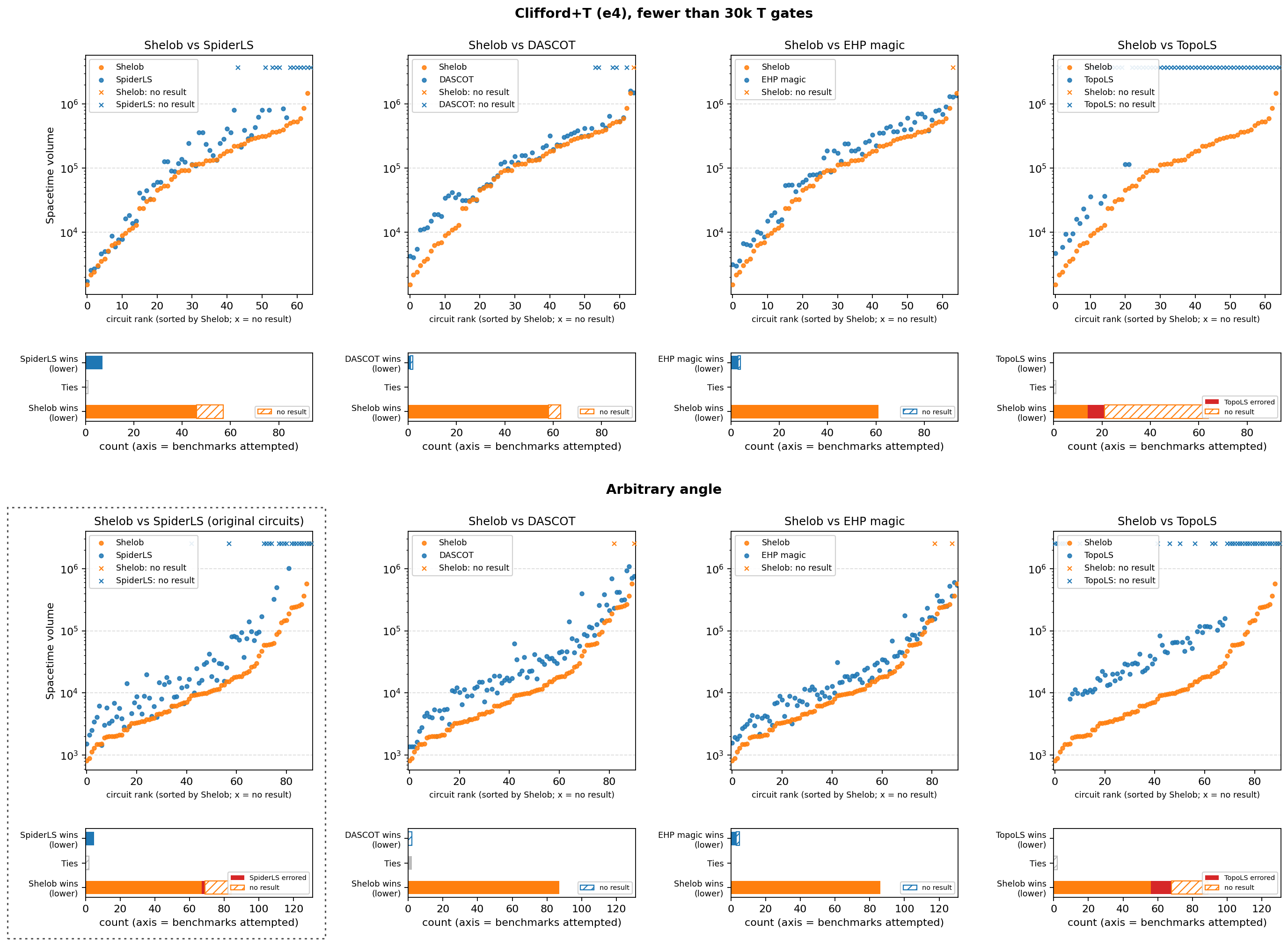}
    \caption{\sys{} as compared with SpiderLS, DASCOT, EHP and TopoLS. Clifford+T has all tools tested on the same decomposed benchmark with only Clifford+T gates with a gridsynth $\epsilon=10^{-4}$, whereas Arbitrary angle is \sys{} on the MQT benchmark and compared tools on their native gate set with in-place T replacement.  }
    \label{fig:spacetime_alltools}
    \Description{Spacetime Comparison}
\end{figure}

\newpage

\begin{wrapfigure}{r}{.5\textwidth}
    \centering
    \includegraphics[width=\linewidth]{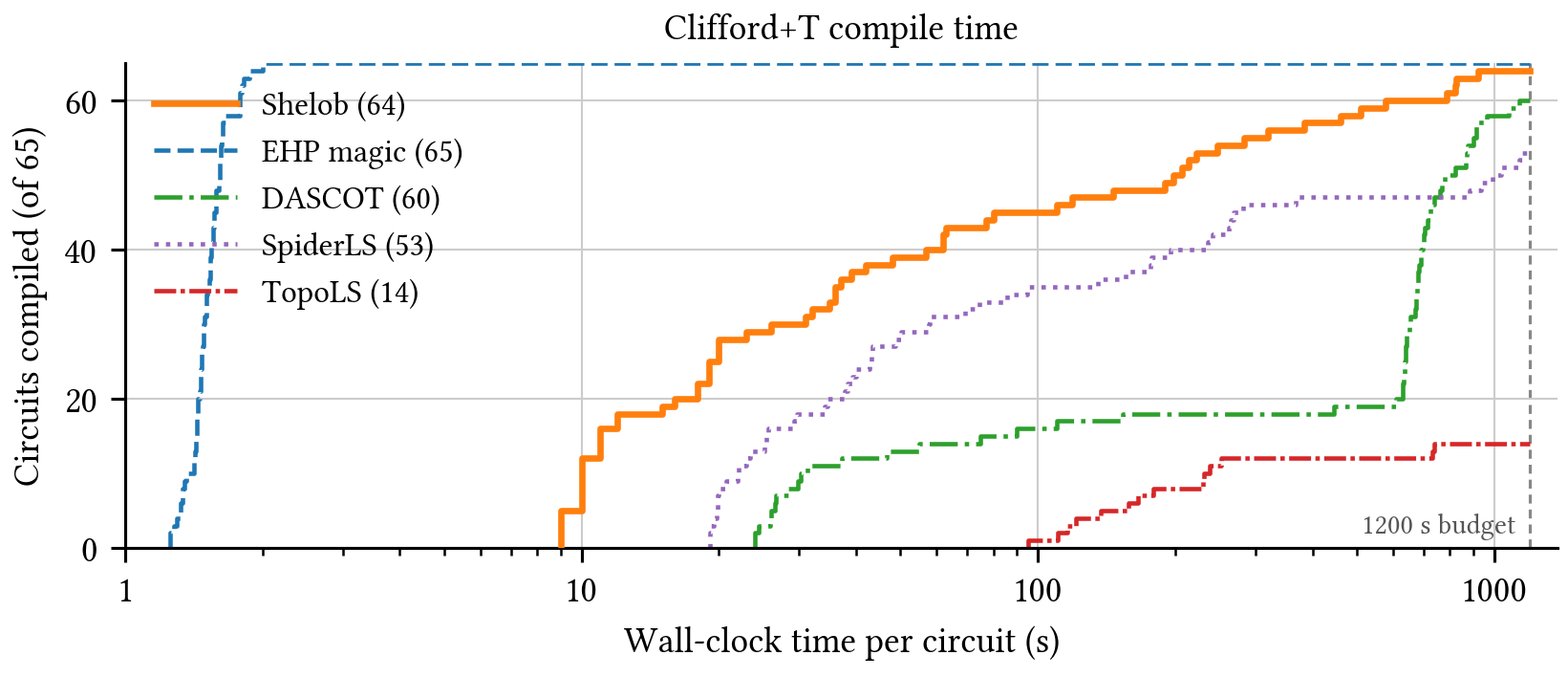}
    \caption{Wall clock time on our fully decomposed Clifford + T benchmark suite.}
    \label{fig:wallclock}
    \Description{wall clock comparison}
\end{wrapfigure}

All STV results are in Figure~\ref{fig:spacetime_alltools}. In the top row, circuits are compared on the Clifford+T (full decomposition) benchmark suite, whereas the bottom row has each tool run on its respective arbitrary angle injection suite. 

\sys's lead is narrowest on more serial circuits, as our Pauli-flow constraint does not allow us to pull sections of the circuit forward even if there is space to do so. 

On the 65 Clifford+T benchmark circuits with fewer than 30k T gates, \sys's schedules use from 1.48$\times$ to 2.72$\times$ less STV than the other compilers, and the least volume of all five compilers on 53 of 65. On the 91 original arbitrary angle circuits, \sys{} uses from 1.67$\times$ to 5.36$\times$ less volume than the other compilers and the least volume of all five on 80 of 91, all while respecting Pauli flow. We attribute this success to the deliberate combination of reduction rules, spider layering, and 3D routing techniques. 

Wall clock time is reported in Figure~\ref{fig:wallclock}. \sys{} compiles faster than most compared tools, losing only to EHP \cite{Hamada_2026}. EHP is written in C++ and does not include Pauli-flow extraction making it more lightweight. 

We check the schedules produced by TopoLS, SpiderLS, EHP, and DASCOT under arbitrary angle circuits for Pauli flow violations. DASCOT violates $0$ times on $91$ compiled schedules, as expected. EHP violates $84$ times on $91$ compiled schedules with inversions of up to $166$ layers. SpiderLS violates $55$ times on $72$ compiled schedules, with inversions of up to $1519$ layers. TopoLS violates $15$ times on $54$ compiled schedules, with inversions of up to two layers. These violations of Pauli flow do not necessarily imply completely uncorrectable schedules (see Shadow Pauli flow in \cite{Mhalla_2026}), but imply no obvious correction routine for the schedules on some number of measurement outcomes.

\section{Ablation Study} \label{sec:ablation}
\begin{figure}[t]
    \centering
    \includegraphics[width=.8\linewidth]{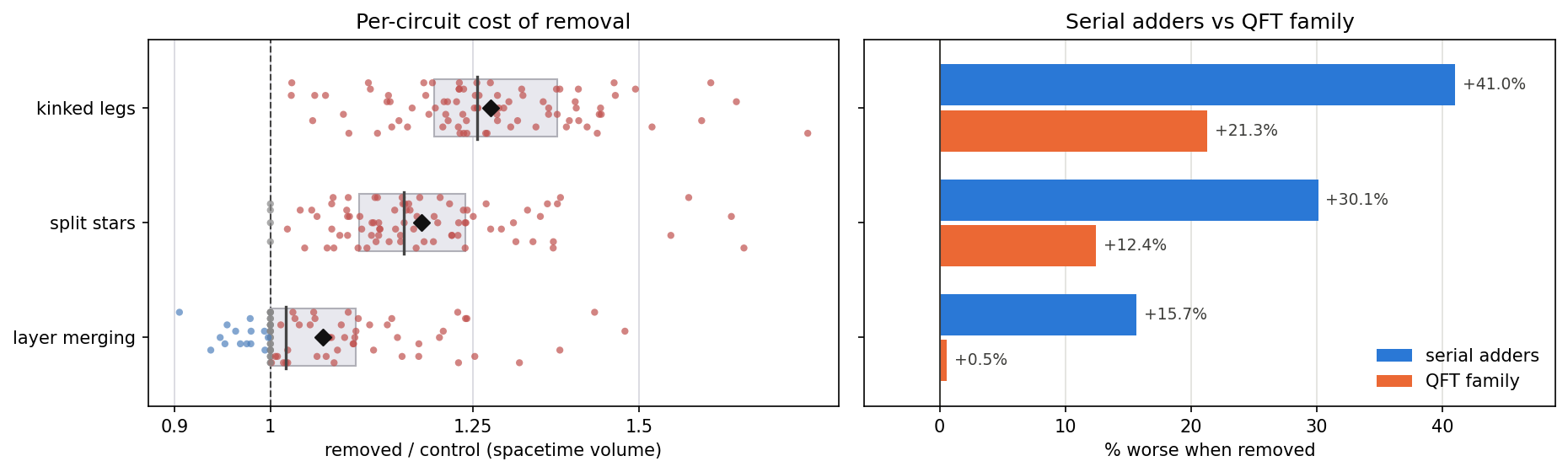}
    \caption{Cost of removing each optimization on STV. Further right means the optimization saves more volume.}
    \label{fig:stv_ablation}
\end{figure}

\sys{} utilizes some key optimizations in order to minimize STV while maintaining Pauli flow. To better understand the effect of these choices we perform an ablation study on three key optimizations. We use a control compilation with all three optimizations enabled, and one run per optimization with only that optimization disabled. All runs use the same build and a 600\,s timeout; 88 circuits route in every run. We report the geometric mean of per-circuit ratios, so every circuit is weighted equally. Figure~\ref{fig:stv_ablation} shows the cost of removing each optimization, per circuit and for the serial adders and the QFT family.

\emph{Kinked legs} removes the need for a $t+1$ concluding merge for one cross-basis leg per joint measurement. This means it reduces timesteps by searching along its already defined path and dipping into the previous timestep. \emph{Split stars} routes a joint measurement with two legs as two regions on opposite faces of its hub, so each region carries a single cross-basis leg and can take a one-step kinked leg. \emph{Layer merging} finds opportunities to collapse layers into one another. All of these optimizations perform best on highly serial circuits, as shown by Figure~\ref{fig:stv_ablation}. This is because most of them take advantage of sparsity within layers to shrink timesteps using space time tradeoffs.

\begin{wrapfigure}{r}{.5\textwidth}
    \centering
    \includegraphics[width=\linewidth]{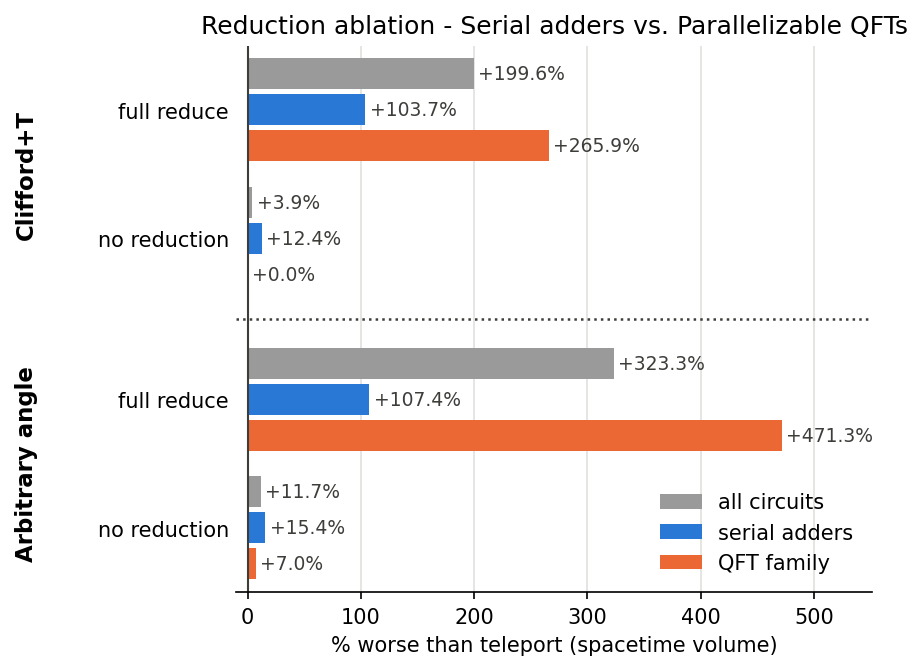}
    \caption{Comparison of \sys{} under phase teleportation, PyZX full reduction and no reduction.}
    \label{fig:PyZX_ablation}
    \Description{Comparison of \sys{} on PyZX reductions}
\end{wrapfigure}

\paragraph{PyZX Reduction} Figure~\ref{fig:PyZX_ablation} compares the control (phase teleportation) with full reduction and no reduction~\cite{kissinger2020Pyzx}. Full reduction reports serious STV increases. In particular, under full reduction the QFT family grows by 265.9\% on Clifford+T and 471.3\% on arbitrary angle circuits over the control. This is attributed to the large spiders created by such simplification, expanding the bounding box and generating artificial serialization on key patches.

\sys{} is ZX-native so PyZX's phase teleportation is a natural added reduction of T gates. However, phase teleportation is not the source of \sys's advantage. With phase teleportation disabled, \sys{} still uses from 1.41$\times$ to 2.31$\times$ less STV than the other compilers on the Clifford+T circuits and from 1.51$\times$ to 4.79$\times$ less on the arbitrary angle circuits, at 3.9\% and 11.7\% more volume than with phase teleportation.

\section{Future Work and Conclusion} \label{sec:conclusion}
We present \sys, a ZX-based lattice surgery surface code compiler with low spacetime volume and adherence to Pauli flow. \sys{} works by utilizing the correspondence between ZX-diagrams and lattice surgery, while ordering every rotation after the measurement outcomes that decide its sign. Most existing compilers do not consider this order, and their schedules respect it on only a fraction of measurement outcomes. \sys{} checks each schedule against the input circuit and against its diagram's Pauli flow, so each schedule that passes both checks is correct on every measurement outcome, and even with this Pauli-flow gating it outperforms state-of-the-art compilers on our central benchmark suite, where their schedules are $1.48\times$ to $2.72\times$ larger. 

As it was not the primary focus of this work, we chose not to actively model the RUS protocol for arbitrary angle injection. A compiler that dynamically schedules based on these outcomes would be a subject for future work. We include arbitrary angle injection to demonstrate how \sys{} improves over other tools as magic state injection occupies less and less of the scheduling process.

\section{Acknowledgments}

The authors would like to thank Sam Jaques for supervising an earlier project with one of the authors that contained many of the same motivating ideas. The authors would also like to thank Samuel Tan for helpful discussions about the lattice surgery model. Also the authors would like to thank Kou Hamada, Yasunari Suzuki, Yuuki Tokunaga for generously allowing us to use their code for benchmarking. 

This work was partially supported by NSF award DMS-2231533. The authors used Anthropic's Claude to assist with creation of this project. Claude was used for code development of the compiler and verification tools as well as in figure generation and text review in paper writing. The authors take full responsibility for the content of this paper.

\section{Data-Availability Statement}
The code is available at \url{https://github.com/VerifiedQC/Shelob}. It contains \sys{}, its verification tools, the independent flow-order checker and the benchmark circuits, with instructions that regenerate every \sys{} result. 

\bibliographystyle{ACM-Reference-Format}
\bibliography{references}

\end{document}